\documentclass[11pt,letterpaper]{article}
\usepackage[T1]{fontenc}
\usepackage[utf8]{inputenc}
\usepackage{lmodern}
\usepackage[margin=1in]{geometry}
\usepackage{microtype}
\usepackage{amsmath,amssymb}
\usepackage{booktabs}
\usepackage{tabularx}
\usepackage{array}
\usepackage{enumitem}
\usepackage{listings}
\usepackage{pgfplots}
\pgfplotsset{compat=1.16}
\usepackage{tikz}
\usetikzlibrary{arrows.meta,positioning,fit,backgrounds,calc}
\usepackage{cite}
\usepackage{xurl}
\usepackage[hidelinks]{hyperref}
\usepackage[font=small,labelfont=bf]{caption}

\hypersetup{
  pdftitle={No Capacity Resurrection: Stateful Testing and Durable Allocation Semantics for Kubernetes Dynamic Resource Allocation},
  pdfauthor={Hsiu-Chi Tsai},
  pdfsubject={Kubernetes Dynamic Resource Allocation correctness and stateful testing},
  pdfkeywords={Kubernetes, Dynamic Resource Allocation, scheduler, model-based testing, resource accounting, distributed systems}
}
\setlist[itemize]{leftmargin=1.4em,itemsep=2pt,topsep=3pt}

\newcommand{\code}[1]{\texttt{#1}}
\newcommand{\toolname}{\textmd{\textsc{DRACheck}}}

\title{\textbf{No Capacity Resurrection: Stateful Testing and Durable\\
Allocation Semantics for Kubernetes Dynamic Resource Allocation}}
\author{Hsiu-Chi Tsai\\
National Yang Ming Chiao Tung University\\
\texttt{hctsai1006@cs.nctu.edu.tw}}
\date{August 2026}

\begin{document}
\maketitle

\begin{abstract}
Kubernetes Dynamic Resource Allocation (DRA) separates mutable device
inventory, published as \code{ResourceSlice} objects, from allocations
committed in \code{ResourceClaim} status. Several allocator paths nevertheless
reconstruct an existing allocation's counter, exclusivity, or compatibility
effect from the current inventory. A later inventory update can therefore
make still-committed capacity appear free.

We define \emph{allocation non-reinterpretation} and
\emph{information-loss monotonicity}, and present \toolname{}, a stateful
testing framework that drives pinned upstream DRA allocator code while a
separate allocation-time ledger checks counter conservation. In a deliberately
adversarial 1,000-trace campaign, the baseline reaches a counter over-commit in
999 traces. Decision-preserving replay provides like-for-like repair evidence
for 876 of those failures; 123 traces diverge before the comparison point and
remain inconclusive. A separate intent-preserving campaign also reports a high
failure yield, but estimates neither deployment prevalence nor request-level
availability.

An allocator-path footprint prototype prevents the tested counter violations
by reading committed charges from allocation-time state rather than mutable
inventory. This is not yet a production DRA implementation: the checker and
treatment share the same historical representation, some compatibility and
reference-closure cases remain open, and no built-in versioned allocation-state
API is evaluated here. The principal contribution of this version is a
precise safety contract, reproducible failure mechanisms, and bounded evidence
for a candidate repair direction.
\end{abstract}

\section{Introduction}

Dynamic Resource Allocation (DRA) is Kubernetes' framework for scheduling
specialized devices (GPUs, NICs, and their partitions) through a
structured, in-tree allocator~\cite{k8sdra,kep4381}. DRA draws a clean
line between two kinds of state. A driver publishes \emph{candidate
inventory} as \code{ResourceSlice} objects, which it may republish at any
time as hardware, partitioning, or health changes. The scheduler records
\emph{committed} allocations in \code{ResourceClaim} status. The first is
mutable; the second is a durable fact about what a running workload holds.

We observe that the allocator blurs this line. When it decides whether a
new claim fits, it reconstructs the effects of \emph{already-committed}
allocations (how much of a shared counter they consume, whether they hold a
device exclusively, which compatibility groups they contribute) by
re-reading the \emph{current} \code{ResourceSlice}. When inventory is
republished between the commit and the next scheduling decision, those
effects can change or vanish. Consider the smallest case:

\begin{quote}\itshape
A counter set has 8\,Gi. Device \code{d1} consumes it entirely and is
allocated. The pool is republished with \code{d1} removed. The scheduler,
recomputing availability from the new slice, no longer sees \code{d1}'s
consumption, believes 8\,Gi is free, and admits a second device that also
wants 8\,Gi.
\end{quote}

The committed workload never released its capacity, but the inventory
update resurrected it in the scheduler's model. This is not a single typo:
the same pattern spans shared counters, device exclusivity, and
compatibility groups, and it has been reported independently by multiple
contributors~\cite{issue140802,issue140797}. It is also a
\emph{design--implementation divergence}: the compatibility-groups
enhancement specifies that the scheduler must record an allocation-time
\emph{snapshot} because ``reading them back from the source
\code{ResourceSlice} is unsafe''~\cite{kep5963}, yet the merged API carries
no such field and the allocator reads live.

We argue the root cause is a missing contract, and make it precise:

\begin{quote}
\textbf{Allocation non-reinterpretation.} An inventory update alone must not
change a committed allocation's scheduler-visible effect, absent an explicit
release, resize, or transfer of ownership.
\end{quote}

To study the class empirically rather than anecdotally, we build
\toolname{}, a stateful tester that drives the pinned upstream allocator and
checks counter conservation against a separate allocation-time ledger. Our
contributions are:

\begin{itemize}
\item Safety properties for inventory-driven allocation
  (\S\ref{sec:model}): allocation non-reinterpretation,
  information-loss monotonicity, and per-resource conservation.
\item A DRA-specific stateful testing harness (\S\ref{sec:design}) with
  deterministic intent generation, decision-preserving and intent-preserving
  replay, first-divergence accounting, and one-minimal trace reduction.
\item Bounded empirical evidence (\S\ref{sec:eval}) for a committed-counter
  resurrection class in pinned allocator revisions. Of 999 baseline failures,
  876 admit like-for-like comparison before the repair point; 123 diverge
  earlier and are reported as inconclusive rather than repaired.
\item An allocator-path footprint prototype and a design-space analysis of
  typed footprints, semantic revisions, and device incarnations. We evaluate
  the counter mechanism directly and use exclusivity, compatibility, and
  consumable capacity as deliberately narrower supporting cases.
\item A claim-evidence separation that distinguishes measured, replayed,
  classified, source-inspected, and hypothesized results, including explicit
  limits on prevalence, availability, and production-readiness claims.
\end{itemize}

\section{Background}
\label{sec:bg}

A DRA pool is published by one driver as one or more \code{ResourceSlice}
objects sharing a \code{(pool, generation)} and a declared slice count; a
pool is complete only when all its slices for a generation are present. A
\code{ResourceSlice} lists \code{Device}s. A device may declare
\code{ConsumesCounters} against a pool-level \code{SharedCounters} set (a
budget shared across devices), a per-device \code{Capacity} that may be
shared across claims when \code{allowMultipleAllocations} is set, and
compatibility groups.

A \code{ResourceClaim} requests devices; on success the scheduler writes a
\code{DeviceRequestAllocation\allowbreak Result} per granted device into claim status.
The scheduler feeds the allocator an \code{AllocatedState} summarizing all
currently-committed allocations, together with the current slices. Crucially,
\code{AllocatedState} records committed \emph{device identities}
(\code{AllocatedDevices}, \code{AllocatedSharedDevice\allowbreak IDs}) but, for shared
counters and compatibility, \emph{not} the amounts those devices consumed:
the allocator recomputes consumption by re-reading the slice. For
consumable capacity, by contrast, \code{AllocatedState} carries an
\code{AggregatedCapacity} map of per-device consumed amounts, a durable
footprint. This asymmetry is central to our results.

Table~\ref{tab:evidence} states what this version establishes per class. The
counter result has the deepest campaign and replay evidence. Exclusivity is a
single deterministic reproducer; compatibility is a bounded group-value case
with unresolved topology/reference-closure behavior; consumable capacity is a
contrasting persisted-state path. These evidence tiers are intentionally not
treated as equivalent.

\begin{table}[tbp]
\centering
\small
\begin{tabularx}{\textwidth}{@{}p{0.14\textwidth}X X@{}}
\toprule
Class & Evidence in this version & Claim boundary \\
\midrule
Shared counters & Pinned source inspection, targeted campaigns, one-minimal traces, bounded enumeration, and decision-preserving replay & Establishes reachable under-accounting and bounded repair evidence; not deployment prevalence, a complete independent proof, or a production API \\
Exclusivity & One deterministic reproducer aligned with public issue evidence & Establishes one reachable overlap mechanism; not a diverse campaign or general repair \\
Compatibility & KEP/API/source comparison and a bounded group-value rewrite case & Establishes unsafe live re-reading for the tested case; topology/reference-closure coverage remains incomplete \\
Consumable capacity & Existing persisted \code{ConsumedCapacity} path and a localization probe & Provides a contrasting precedent for materialized allocation-time state; does not prove that one encoding is uniquely sufficient \\
\bottomrule
\end{tabularx}
\caption{Evidence tiers and claim boundaries. Quantitative campaign values are
author-reported in this arXiv source package because the executable artifact
and raw outputs are not included with the manuscript source.}
\label{tab:evidence}
\end{table}

\section{Safety Properties}
\label{sec:model}

We model a pool as a counter total $T$, a set of committed allocations
$A$ each with an allocation-time footprint $f(a)$ (the consumption it
committed to), and a mutable inventory $I_t$. The allocator, given $I_t$
and the identities in $A$, decides whether a new claim is admitted.

\paragraph{When an allocation is \emph{committed}.} We fix the term precisely: an
allocation is committed once the scheduler writes it to
\code{ResourceClaim.status.allocation} in its Reserve step. This precedes Pod binding
and the driver's \code{NodePrepareResources}; the defect we study is a
\emph{scheduler-view} one, so from the status write onward the allocator must account
the allocation from durable state whether or not the Pod has bound or the device has
been prepared. We do not model kubelet preparation or device runtime state (they are a
separate concern, \S\ref{sec:threats}); $f(a)$ is the consumption recorded at that
status write.

\paragraph{NoCounterOvercommit.} For every counter,
$\sum_{a \in A} f(a) \le T$ must hold after any admitted allocation. $f(a)$
is fixed at commit time and is unaffected by later changes to $I_t$.

\paragraph{Allocation non-reinterpretation.} For a committed allocation
$a$ and inventory update $I_t \to I_{t+1}$ with no explicit release/resize
of $a$, the scheduler-visible effect of $a$ must be unchanged; when the
allocator cannot prove it unchanged, it must fail closed rather than treat
the effect as absent.

\paragraph{Information-loss monotonicity.} If the scheduler knows
\emph{less} about committed allocations, the set of safe new allocations
must not \emph{grow}: losing committed-state information may reduce
availability, but must never increase allocatable capacity. This
generalizes ``fail closed when unsure'' into a design principle and is the
property a presence-only fix satisfies only partially (\S\ref{sec:eval}).

\paragraph{NoDedicatedOverShared.} A device with a live committed share
must not be granted as a dedicated (exclusive) allocation.

\paragraph{NoIncompatibleCoallocation.} Devices co-allocated on a counter set
must share a compatibility group; a committed device that declares no group
imposes an \emph{allEmpty} constraint (only other no-group devices may join).
The committed group is fixed at commit time and must not be re-read from a
mutated inventory.

\paragraph{NoCapacityResurrection.} A committed consumable-capacity consumption
must not be resurrected (freed) by a republished slice; the committed amount is
recorded durably in \code{AggregatedCapacity} and is unaffected by later changes
to $I_t$.

These four are \emph{separate} correctness properties, and \toolname{} gathers
\emph{deliberately unequal} evidence for them: \emph{NoCounterOvercommit} by a deep, stateful
adversarial campaign and a code-path fix; \emph{NoIncompatibleCoallocation} by a bounded
\emph{parametric} campaign (paired replay, a negative control, and a liveness gate) with
the same durable fix, plus a single reproduced scenario with two controls;
\emph{NoCapacityResurrection} as a campaign-scale positive control (consumable capacity already
carries the durable footprint the counter fix adds, so the property holds
\emph{structurally} -- the empty-footprint arm localizes the deciding field but is
off-manifold, so the causal evidence remains the counter experiment); and
\emph{NoDedicatedOverShared} by a gated fork fix + paired replay + liveness (a fix-demonstration
whose outcome is deterministic, not a diverse campaign). This is a counter-correctness study, not a
complete cross-feature solution; each claim is scoped to the evidence tier of
Table~\ref{tab:evidence}.

\section{\toolname{} Design}
\label{sec:design}

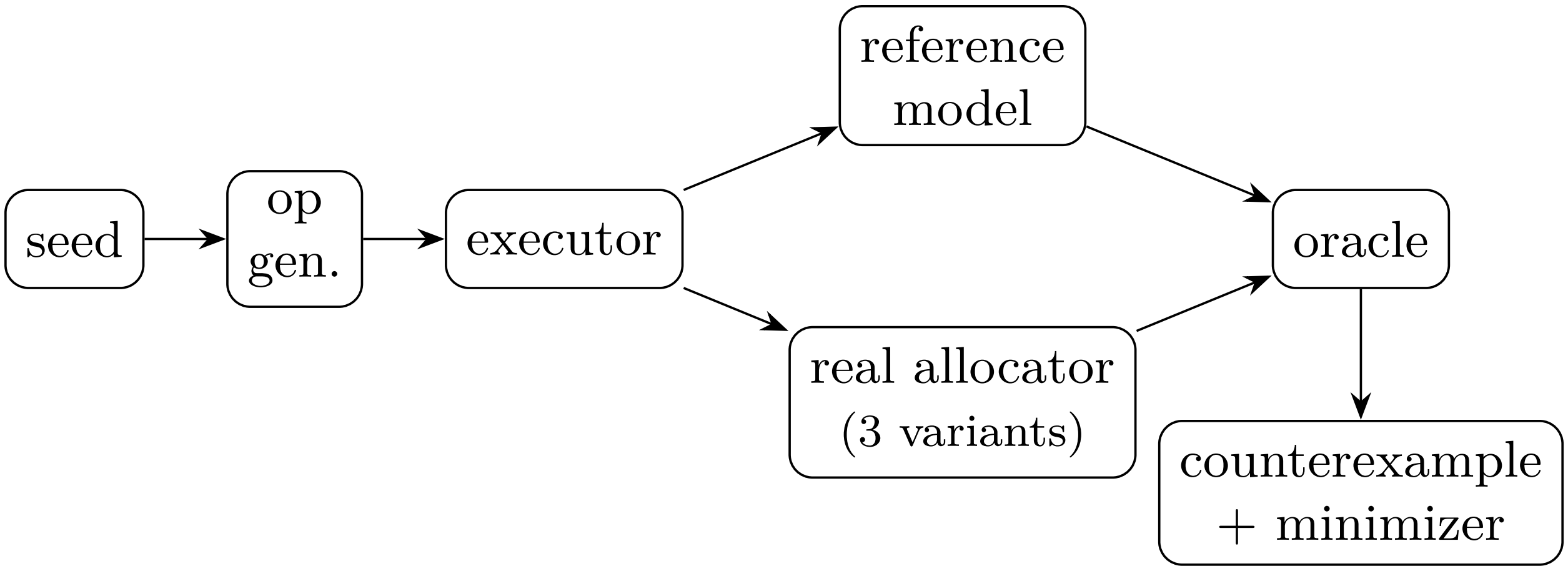
\begin{figure}[tbp]
\centering
\resizebox{\columnwidth}{!}{%
\begin{tikzpicture}[
  font=\footnotesize,
  box/.style={draw, rounded corners, align=center, inner sep=3.5pt, minimum height=6mm},
  >={Stealth[]},
]
\node[box] (seed) {seed};
\node[box, right=5mm of seed] (gen) {op\\gen.};
\node[box, right=5mm of gen] (exec) {executor};
\node[box, right=36mm of exec] (oracle) {oracle};
\node[box] (ref)   at ($(exec)!0.5!(oracle) + (0,10mm)$) {reference\\model};
\node[box] (alloc) at ($(exec)!0.5!(oracle) - (0,10mm)$) {real allocator\\{\scriptsize (3 variants)}};
\node[box, below=8mm of oracle] (min) {counterexample\\+ minimizer};
\draw[->] (seed) -- (gen);
\draw[->] (gen) -- (exec);
\draw[->] (exec) -- (ref);
\draw[->] (exec) -- (alloc);
\draw[->] (ref) -- (oracle);
\draw[->] (alloc) -- (oracle);
\draw[->] (oracle) -- (min);
\end{tikzpicture}%
}
\caption{[System architecture; not a measurement] \toolname{}. A seeded
generator emits a replayable operation sequence; the executor drives the real
allocator (any of the three variants, optionally with a witness-corrected view) while a
separate ledger tracks allocation-time committed consumption. The oracle compares them
after each admitted allocation; violations are minimized.}
\label{fig:arch}
\end{figure}

\toolname{} (Fig.~\ref{fig:arch}) imports the real upstream
allocator package pinned at commit \code{8bb18a99de19} and drives its public
\code{NewAllocator}/\code{Allocate} entry points; the buggy logic under
test is the unmodified library code. (The module is vendored through a
\code{go.mod} \code{replace} onto a local fork of that exact commit; the fork's
default gate-off path produces byte-identical campaign \emph{outputs} to the pristine
module across every campaign---verified by building the pristine binary and diffing the
outputs (the binaries differ by the added field and gated code)---so the
baseline exercises the unmodified upstream behavior, and the fork adds only the
gated durable fix evaluated in \S\ref{sec:eval}, reproduced by
\code{prototype.patch}.) A \emph{world} holds a counter total,
the current (mutable) slice as a device$\to$consumption map, and the set of
committed allocations with their frozen footprints.

\paragraph{Generation and execution.} Each step randomly applies one
operation: allocate a new claim (driving the real allocator; on success we
record the picked device's current consumption as the committed
footprint), drop a committed device from the slice, shrink a committed
device's consumption in place, release a committed claim, or add a free
device. The step distribution is \emph{deliberately mutation-heavy}: allocate
$40\%$, mutate a committed device (drop or in-place shrink, evenly) $30\%$,
release $12\%$, add a free device $18\%$. This over-samples exactly the
operations that stress the committed-versus-inventory contract, so the resulting
hit rate is an adversarial yield of this distribution, not a workload rate; a
real driver's update frequency, and hence any production incidence, would come
from telemetry or an update-history corpus we do not have. On each admitted
allocation the oracle checks \emph{NoCounterOvercommit} against the reference
model; a violation ends the sequence with a recorded trace.

\paragraph{Restart invariance.} The allocator is stateless per call: it rebuilds
all committed accounting from \code{AllocatedState} and the current slices on every
\code{Allocate}, so each campaign step is already a cold reconstruction and
\emph{NoCounterOvercommit} exercises the reconstruction-correctness check. This
alone is \emph{not} a real restart, however: the campaign reconstructs
\code{AllocatedState} from an in-process committed set, not from persisted API
objects. We close that gap against a private kube-apiserver backed by etcd (random
loopback ports; never the production etcd), in modes of increasing fidelity:
\begin{itemize}\itemsep2pt
\item \emph{Round-trip}: writes the full typed record --- the allocation-result identity
  (claim UID, request, share ID, device incarnation) plus the schema version and typed
  per-counter charges --- through
  a real \code{UpdateStatus} subresource and confirms every field survives
  apiserver$\to$etcd$\to$apiserver.
\item \emph{Chain}: allocates, persists the typed status, drops all in-memory state,
  reconstructs the committed set fresh from etcd, mutates the inventory, and allocates
  again --- the baseline reconstructs from the mutated slice and over-commits while the
  durable footprint refuses.
\item \emph{Skew}: a ten-row matrix of API-evolution scenarios (footprint absent, gate-off,
  grandfathered, malformed, corrupt), each confirmed safe with a load-bearing negative control.
\item \emph{Restart}: a real control-plane restart --- \emph{kills the kube-apiserver process}
  and starts a fresh one against the same on-disk etcd data directory (etcd's process ID is
  unchanged across the kill, the apiserver's changes), so the footprint is reconstructed by a
  new apiserver from persisted state and still refuses the over-commit.
\item \emph{Built-in carrier}: uses the existing
  \code{consumedCapacity} allocation-result field as a concrete carrier through
  the built-in \code{resource.k8s.io/v1} status subresource. The manuscript
  reports pruning, validation, multi-result reconstruction, and protobuf-wire
  checks. This demonstrates the persistence boundary of an existing field; it
  is not a dedicated counter/compatibility API and the underlying logs are not
  included in the present source package.
\item \emph{Real scheduler binary}: the modes above still run the reconstruction in \emph{our}
  process against a private apiserver. To remove that last stand-in we also ran it on an unmodified
  \code{kube-scheduler} \code{v1.36.3} binary on a live single-node \code{resource.k8s.io/v1}
  cluster with the upstream NVIDIA DRA driver. A device committed in a real \code{ResourceClaim}
  status survived a genuine scheduler \emph{process} kill (fresh container, empty in-memory state at
  start-up), and the restarted scheduler reconstructed the commitment from the status and refused a
  net-new claim for the same device --- an emitted \code{FailedScheduling} event gates the
  assertion, so ``unallocated'' cannot pass while no scheduler yet leads. This exercises the
  durability \emph{boundary} on the real binary (the scheduler's own
  \code{GatherAllocatedState}, not our reader); the device is a whole GPU with no counters, so it
  does not exercise the over-commit \emph{fix}, which still needs partitionable hardware or the
  recompiled field below.
\end{itemize} This carrier holds a scalar per-device charge;
the richer typed record (the allocation-result identity --- claim UID, request, share ID,
device incarnation --- plus the schema version and typed per-counter charges) is the one round-tripped by the round-trip mode above. What remains is \emph{one field, not the
mechanism}: \code{consumedCapacity} is consumable capacity's footprint, used here as
the concrete carrier because the prebuilt apiserver already serves it; a dedicated
counter/compat field on \code{DeviceRequestAllocation\allowbreak Result} is a one-field addition of
the same shape, but a prebuilt apiserver prunes a \emph{new} built-in field until it is
recompiled from a patched \code{k8s.io/api}. That recompile, and a multi-node, multi-replica,
or version-skewed run (the single-node real-scheduler restart is done above), are the remaining
durability work (\S\ref{sec:remains});
the write/read path, status subresource, the built-in type's compiled validation,
protobuf-to-etcd persistence, real apiserver process restart, and \code{List}
reconstruction are all exercised on the built-in type today (OpenAPI validation is the
CRD path, exercised by the round-trip mode), and the model is one node, one pool, one counter.

\paragraph{Determinism.} Because Go map iteration is randomized, the order
in which devices are presented to the allocator (and thus which device it
picks) would differ run to run, making counterexamples irreproducible. We
sort every behavior-affecting map iteration, so a seed replays
byte-for-byte (verified by a double-run diff).

\paragraph{Minimization.} A violating sequence is recorded as a concrete
op list and delta-debugged~\cite{zeller} to a \emph{1-minimal} counterexample: we drop any
single op whose removal still yields a violation, to a fixpoint, replaying each
candidate through the real allocator, so that in the result no single op can be
removed without losing the violation. We use ``1-minimal'' in the precise
delta-debugging sense (no \emph{single} deletion preserves the violation under
our replay semantics); it does not claim the \emph{globally} shortest counterexample,
since we do not search over operation reorderings or simultaneous multi-op
deletions. Traces of tens of ops reduce to a handful (\S\ref{sec:eval}).

\paragraph{The witness prototype.} We model the proposed fix without
patching the allocator: before allocating, we reconstruct the pool view so
that every committed device appears with its \emph{recorded}
(allocation-time) footprint (re-added if dropped, restored if
shrunk), and drive the \emph{real} allocator on that corrected input. A
production implementation would carry the footprint in the allocation
result; correcting the input is intended to yield the same decision the
allocator would make given a durable footprint, assuming counter accounting
depends on the slice only through the consumption the allocator recomputes.

\paragraph{Allocator-path footprint prototype.} To remove that assumption we also
implement the fix in the allocator code path, not just its input. In a local
fork we add a durable per-device counter footprint to \code{AllocatedState} and
change \code{checkAvailableCounters} to subtract each committed device's
footprint from that durable state instead of re-reading \code{ConsumesCounters}
from the current slice; the live \code{ResourceSlice} is left exactly as the
workload mutated it. This approximates one candidate production design--committed effect read from durable state with inventory untouched--and lets us evaluate
the fix \emph{paired}: the same recorded operation sequence runs through the
unmodified path and the patched path, so the only difference is where the
committed charge comes from.

\paragraph{Self-verification.} A \code{selfcheck} mode guards the harness
itself: it confirms that forcing a specific implementation actually
switches allocators (a build supporting only ``stable'' rejects a feature
only ``experimental'' supports), and that the witness result is not
tautological (the baseline, which reads the current slice, violates the
very seed the witness closes, so the frozen footprint, not the harness, is
what closes it).

\section{Evaluation}
\label{sec:eval}

We run \toolname{} against the upstream allocator, pinning the
\code{dynamic-resource-allocation} module at commit \code{8bb18a99de19}
(2026-07-26) and \code{k8s.io/api} at \code{a9c6d6c7c5a6}. Unless noted,
campaigns use 1000 seeds of up to 100 operations.

\begin{figure}[tbp]
\centering
\begin{tikzpicture}
\begin{axis}[
  ybar stacked, width=0.97\textwidth, height=5.2cm,
  ylabel={Seeds with a violation},
  ymin=0, ymax=1120,
  xtick={1,2,3},
  xticklabels={Baseline,{Presence-only\\(classified)},{Footprint\\prototype}},
  x tick label style={align=center,font=\scriptsize},
  bar width=24pt, enlarge x limits=0.30,
  legend style={at={(0.97,0.97)},anchor=north east,font=\scriptsize,draw=none,fill=none},
]
\addplot[fill=gray!35,draw=black] coordinates {(1,822) (2,0) (3,0)};
\addplot[fill=gray!70,draw=black]  coordinates {(1,177) (2,177) (3,0)};
\legend{device dropped, consumption shrunk in place}
\node[font=\scriptsize,anchor=south] at (axis cs:1,999) {999};
\node[font=\scriptsize,anchor=south] at (axis cs:2,177) {177};
\node[font=\scriptsize,anchor=south] at (axis cs:3,0)   {0};
\end{axis}
\end{tikzpicture}
\caption{Evidence layers for the targeted counter campaign. The baseline
reports 999 violating seeds. The 822/177 split classifies failures by whether a
presence-only guard could observe the committed DeviceID as absent or still
present-but-shrunk; the PR itself is not executed here. The footprint arm
reports zero violations in its own campaign. Decision-preserving replay later
provides like-for-like evidence for 876 failures; 123 diverge before comparison.}
\label{fig:main}
\end{figure}
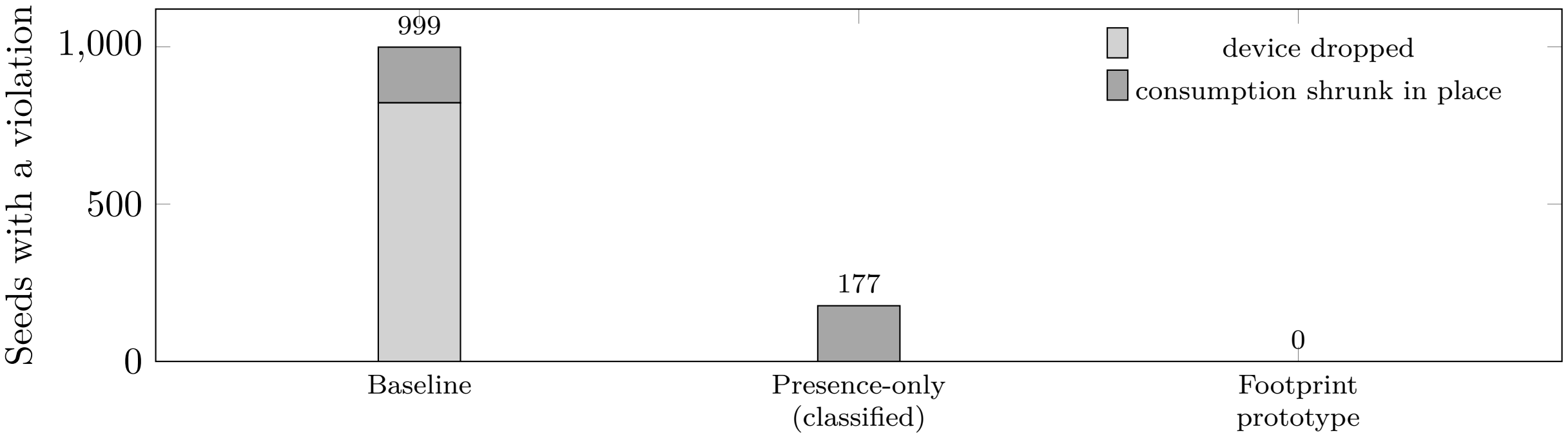

\paragraph{The counter over-commit is easy to reach.} Figure~\ref{fig:main}
shows violations of \emph{NoCounterOvercommit} under three regimes. Against
the current allocator, 999 of 1000 seeded sequences reach an over-commit.
This is an adversarial yield, not a deployment rate: the generator may drop
and shrink committed devices, so a high hit rate says the class is easy to
reach, not that it occurs on almost every cluster. The 822/177 split is the
\emph{reach of a presence-only fix}~\cite{pr140806} on the 999 minimized traces,
not the trigger classification itself: in 822 the committed device is
\emph{absent} from the republished slice, which such a fix catches by pausing the
pool; in 177 it is \emph{present but shrunk} in place, which the fix misses, so it
satisfies information-loss monotonicity only partially. A separate trigger
ablation (\S\ref{sec:eval}) instead counts which single committed-mutation
operator is independently sufficient---743 drop, 258 shrink, a few traces both,
so overlapping---which is why those counts differ from this mutually-exclusive
presence-only split. The footprint prototype
(\S\ref{sec:design}) addresses both triggers.

\paragraph{Minimal counterexample.} Delta-debugging a surviving sequence
yields a seven-operation trace (Fig.~\ref{fig:cex}): two devices are
allocated (consuming 6 of the 8\,Gi), one committed device is shrunk in
place, a free device is added, and a final allocation is admitted that
pushes true committed consumption to 10\,Gi against an 8\,Gi counter. The baseline
allocator admits it; under the witness it is refused.

\begin{figure}[tbp]
\begin{lstlisting}
0. add    d0 (2Gi)
1. add    d1 (4Gi)
2. alloc  c0  -> d0  (footprint 2Gi)
3. alloc  c1  -> d1  (footprint 4Gi)   [committed 6Gi]
4. shrink d1 -> 2Gi  (committed, still present)
5. add    d3 (4Gi)
6. alloc  c5  -> d3
   => committed 2+4+4 = 10Gi > 8Gi  VIOLATION
      (survives presence-only fix; d1 is present)
      baseline: admitted | witness: refused
\end{lstlisting}
\caption{[Replayed] Minimized counterexample (7 ops) for the shrink-in-place class,
1-minimal and deterministically replayable from its seed. Claim and device IDs are
preserved from the pre-minimization trace, so they are non-contiguous.}
\label{fig:cex}
\end{figure}

\paragraph{The bug is in shared logic, not one variant.} DRA ships three
allocator variants (stable, incubating, experimental). They are not
independent reimplementations: upstream maintains them by copying each into
the next and extending it (a \code{diff.sh} in the source tree diffs each
variant against the previous one), so the counter live-read logic is shared
structure rather than three separate designs. Table~\ref{tab:diff} runs the
campaign against all three; the counts are identical, as expected when the
defect sits in that shared logic rather than in a variant-specific change. We
report this as a consistency check, not three independent confirmations.

\begin{table}[tbp]
\centering
\small
\begin{tabular}{lccc}
\toprule
Variant & Baseline & Survive \cite{pr140806} & Witness \\
\midrule
stable       & 999/1000 & 177 & 0 \\
incubating   & 999/1000 & 177 & 0 \\
experimental & 999/1000 & 177 & 0 \\
\bottomrule
\end{tabular}
\caption{[Measured campaign; Survive column modeled; consistency check] The campaign
run against each shipped allocator variant (1000 seeds). The ``Survive'' column models
the presence-only fix and ``Witness'' is the footprint prototype; neither patches the
allocator. The variants share substantial copied code, so identical counts are a
consistency check, not three independent confirmations.}
\label{tab:diff}
\end{table}

\paragraph{A second semantic: exclusivity.} The same principle applies to
device exclusivity. We commit a shared allocation of a device, then
republish it with \code{allowMultipleAllocations} disabled, then request it
dedicated. The allocator's in-use check consults only
\code{AllocatedDevices}, never \code{AllocatedSharedDevice\allowbreak IDs}, so the live
share is invisible and the dedicated grant is admitted, an overlap
(\emph{NoDedicatedOverShared} violated), matching a filed
issue~\cite{issue140797}.

\paragraph{A merged fix, guarded.} \toolname{} also encodes
issue~\cite{issue134100}, a consumable-capacity re-share bug (opposite
direction: a false rejection) fixed upstream. Our scenario confirms the fix
holds on the pinned revision in both variants that support the feature, and
a negative control (shrinking the counter below the device's
own consumption so it cannot be allocated at all) confirms the counter is
genuinely enforced, so the pass is a real re-share.

\paragraph{Bounded repair evidence.} The aggregate baseline and
footprint campaigns report 999 and 0 counter violations, respectively, but
those totals are not a paired causal estimate. In decision-preserving replay,
876 of the 999 baseline failures follow the same allocation trajectory through
the unsafe grant and are refused by the footprint path. The other 123 traces
diverge earlier and are therefore inconclusive: the mechanism may be effective,
but the experiment cannot distinguish repair from changed selection. We report
zero prototype-introduced counter violations in the tested traces. Because the
counter oracle and treatment both use the allocation-time ledger, this result
is best interpreted as allocator-path integration evidence, not an independent
proof that the representation is complete.

\paragraph{Availability remains unresolved at request level.} The cumulative
campaign admits differ substantially after the first corrective refusal. Once
the two arms enter different states, later requests are not like-for-like, so
aggregate admission counts cannot be interpreted as a false-rejection rate or
a retained-availability estimate. A valid comparison requires an independent
safe-feasibility oracle for each request and must separate necessary safety
refusals, collateral refusals, and trajectory cascades. We therefore report the
raw admission gap as a diagnostic observation, not as evidence that either arm
provides higher usable availability.

\paragraph{Diagnostic cost measurements.} We separate presence, the read itself, and obtaining
the footprint. \emph{Presence}: a kube-scheduler built with the fix but with the
durable footprint left unpopulated, so the branch is compiled in but never taken, is
within run-to-run noise of the pristine scheduler at 500 and 1000 nodes (a
drift-controlled comparison that interleaves the two binaries; a naive sequential
comparison instead shows a spurious slowdown that is an artifact of throughput
drifting down over the run). The added field and the untaken branch cost nothing.

\emph{The durable read itself} is the cost that matters, and a rigorous Go benchmark
(\code{go test -bench}, \code{perfread}, \code{b.N}-stable, \code{count}$\geq$2)
resolves it cleanly by driving the per-\code{Allocate} read with $n$ committed devices
\emph{in one pool} ($n=10^2$ to $5{\times}10^3$) --- the only configuration that makes
the per-pool subtraction loop iterate. With the typed footprint pre-supplied (the
production shape, in which the scheduler reads the committed footprint from
\code{ResourceClaim} status), a durable-mode allocation costs about $1.4$ to $1.6\times$
the base allocation (ratio of per-arm means over 10 \code{b.N}-stable runs at each $n$:
$1.47\times$ at $n{=}100$, $1.41\times$ at $1000$, $1.61\times$ at $5000$, with tight,
non-overlapping per-arm 95\% CIs --- e.g.\ base $[109,125]$ vs.\ durable $[160,185]$~\textmu s
at $n{=}100$), memory about $1.4$ to $1.7\times$ (measured on an Intel Core~i5-14500,
\code{linux/amd64}, 20 hardware threads, Go~1.26, quiescent; the \code{go test -bench}
headers under \code{results/perf-read/} record the machine). This is \emph{not} the read in isolation:
with the gate on, each \code{Allocate} rebuilds the per-pool committed index ($O(n)$) and
then reads the footprint ($O(n)$), while the base arm skips both --- the same
index-build-plus-read materialization we separate out for \code{scheduler\_perf}. A
production allocator that maintains the footprint index incrementally, as consumable
capacity does, rather than rebuilding it each cycle would pay less, and we cannot isolate
the read alone in this prototype. The legacy-status shape, which additionally re-derives the
typed record every cycle, is about $1.9$ to $2.2\times$. This is a real, non-trivial per-allocation
overhead: \emph{not} near-zero. (An earlier one-shot micro-benchmark that swung from
$-66\%$ to $+85\%$ was too noisy to quote and is retracted in favor of this
\code{b.N}-stable form.)

\emph{Obtaining the footprint end-to-end.} We drove the read through a real in-process
kube-scheduler, API server, and etcd (the upstream \code{scheduler\_perf} harness,
compatibility-groups workload at 500 and 1000 nodes), but that harness \emph{does not
exercise the read}, for two reasons we established with an in-allocator sentinel.
First, a measurement bug: the footprint-population call activates the durable gate
itself, so the ``read-off'' arm ran the same branch as the ``read-on'' arm until we
forced the gate off; the identical-configuration comparison gave only $-0.23\%$ (CI
includes zero), not the $-4.2\%$, which reflects the reconstruction scaffold, not the read
(the structural reason next). Second, and structural: the workload gives each node one pool of two
devices and each claim consumes both, so a pod fits only where \emph{none} are
committed --- every measured pod allocates into a pool with zero committed devices (the
sentinel reads \code{committedInPool}${=}0$ at the branch, and the structure forces it:
500 committed devices sit over 250 pools, none in a target pool). The
per-pool subtraction never runs. \code{scheduler\_perf} on this workload therefore
bounds only the \emph{measurement scaffold} --- the reconstruction bridge that rebuilds
the footprint from the slices each cycle (about $44\%$ at 1000 nodes) plus the per-cycle
typed-record materialization --- neither of which the production design pays. We
\emph{withdraw} the $-4.2\%$ scheduler-level read figure; the read cost is the
microbenchmark above. Indexing the footprint by pool, mirroring how
\code{consumedCapacity} is read by device ID, matters asymptotically: the pool-indexed
read is $O(\mbox{committed devices in the pool})$, whereas a naive per-pool rescan of
the whole committed set is $O(\mbox{total committed devices})$. The same benchmark also
exposed an $O(\mbox{all slice devices in the pool})$ index the hardened allocator built
\emph{unconditionally}, dead in the all-authoritative steady state; we made it lazy,
restoring the $O(\mbox{committed})$ property.

\paragraph{What production would pay, and what we have not measured.} A possible production
design would avoid reconstruction: it carries the footprint in the allocation result, as
consumable capacity already does (a \code{DeviceRequestAllocation\allowbreak Result} with a
\code{consumedCapacity} entry serializes to about 55 bytes protobuf, 114 as JSON,
measured against the k8s~1.36 type via \code{drarsize}), read back by device
ID and maintained incrementally rather than rebuilt from inventory. The allocator-path prototype uses the pool-indexed lookup measured above; we do \emph{not} claim it is near-free
--- it is a real ${\sim}1.4$--$1.6\times$ per-allocation durable-mode overhead (index build $+$ read), small in absolute terms
only because a realistic pool holds few partitionable devices (tens of microseconds at
$n\leq100$). The write path --- a per-claim status-byte delta on a status write the
scheduler already issues, plus a \code{List}-based cold reconstruction --- is bounded by
a real \code{envtest} apiserver$+$etcd floor (\code{perfstatus}, on the
\code{consumedCapacity} precedent), not asserted. What remains unmeasured, as
Table~\ref{tab:evidence} records for counters: etcd write amplification under sustained
load, and restart reconstruction at scale.

\paragraph{Scope of the implementation evidence.} The evaluated
mechanism is a local structured-allocator fork with an internal durable read.
The manuscript describes API-server, persistence, and scheduler-restart
experiments, but this arXiv v1 source archive contains only the manuscript
sources; it does not contain executable code, raw logs, environment manifests,
or a public immutable artifact. Those experiments are therefore
\emph{author-reported} in this version and are not independently auditable from
the submitted source package. More importantly, the work does not introduce a
built-in, versioned counter/compatibility footprint field in
\code{DeviceRequestAllocation\allowbreak Result}; using an existing capacity field or a
custom carrier demonstrates feasibility, not a complete DRA rollout design.
The paper consequently claims an allocator-path mechanism prototype, not a
production-ready Kubernetes feature.

\paragraph{One root cause, two trigger classes, not 156 bugs.} The 999 failing
seeds are an adversarial yield, not a prevalence rate. The primary unit is a single
semantic root cause (consumption reconstructed from the \emph{mutable} inventory
rather than the durable committed footprint), exercised by two independently
sufficient trigger classes: a committed device \emph{dropped} from the republished
slice (743 minimized traces) and one \emph{shrunk} in place (258; a few traces use
both). These per-trigger counts \emph{overlap} (a trace can satisfy both), so they
differ from the mutually exclusive $822/177$ presence-only split reported earlier, which
instead partitions the 999 by the single operation the presence-only
fix~\cite{pr140806} keys on (device \emph{absent}, 822, versus present-but-shrunk, 177). A \emph{trigger ablation} -- holding a mutation operator out of the
\emph{generator}, which is a causal intervention on the generator and not a
pre-registered developer-invisible test corpus -- shows that either encoded mutation operator is sufficient under this generator and that allocate/release churn alone does not trigger the recorded counter violation: with shrink held out of the generator the campaign still over-commits on
999/1000 seeds, with drop held out likewise 999/1000, and with \emph{both} held out
the yield collapses to 0/1000.
That last control is an intervention on the generator: within the modeled operation family it localizes the recorded violation to committed-device mutation and confirms
the ablation mask is live rather than a no-op. Delta-debugging reduces the 999 to 156
distinct minimized \emph{operation-kind sequences}, but the signature is literally the
comma-joined sequence of surviving operation kinds (e.g.
\code{add,add,alloc,shrink,alloc}), a syntactic key that ignores device identity,
quantities, claim relationships, and counter topology; we report it as syntactic
coverage, not as 156 semantically distinct bugs. The campaign attains full op-kind
transition coverage (all $5\times5$ edges, a saturating completeness check on the
generator, not a difficulty score), a 2.1$\times$ minimization, and a median
time-to-first-failure of 14 operations. The yield tracks the trace budget, rising
from 1.4\% at 5 operations to 100\% at 160, which confirms it measures reachability
under one adversarial generator (the allocate/mutate/allocate distribution), not
deployment incidence, broad state-space exploration, or superiority over undirected
fuzzing.

\paragraph{A third semantic: compatibility.} Compatibility groups
provide supporting evidence for the same lifetime distinction. In the tested
case, a committed peer is allocated in group \code{mig}; the inventory is then
republished with the same DeviceID in group \code{vgpu}; a second
\code{vgpu} device is incorrectly admitted when the allocator reads the peer's
group from the live slice. A stored group value prevents that particular
co-allocation when counter-set membership remains unchanged. This does not
establish a complete compatibility repair. If the live
\code{ConsumesCounters} membership is removed, moved, or can no longer resolve
the historical counter-set reference, an implementation that consults live
inventory to determine applicability can still drop the committed constraint.
A production representation must therefore persist both the value and the
allocation-time applicability/reference closure, or fail closed when either
cannot be reconstructed.

\section{Why Capacity Does Not Over-commit}
\label{sec:contrast}

The counter class over-commits, and the compatibility path reconstructs
committed state the same way; consumable capacity does not. The difference is
where the allocator obtains committed consumption. For counters it reconstructs consumption by
re-reading the mutable slice; for capacity it reads a durable per-device
footprint that the allocation result records in
\code{AllocatedState.AggregatedCapacity}, which the scheduler populates
jointly with the share itself.

The over-commit state is therefore \emph{unrepresentable} for capacity
on-manifold: because the footprint is written together with the share, no
valid \code{AllocatedState} records a share without its consumption, so
ordinary slice mutation cannot make the allocator under-count. Counters have
no footprint field at all, so their unsafe state is not a corner case but the
default, reached by any republish.

To confirm the allocator actually relies on the footprint rather than the
share identity, we probe it with a deliberately \emph{off-manifold} input: we
commit a $2$-unit share of a capacity-$4$ device, republish it shrunk to
capacity $2$, and issue a second request for $2$, holding
\code{AllocatedSharedDevice\allowbreak IDs} fixed while varying only
\code{AggregatedCapacity} (Table~\ref{tab:contrast}). With the footprint the
allocator refuses; with it emptied (a state the scheduler never emits) it
admits and over-commits. The decision follows the footprint, not the share
identity.

\begin{table}[tbp]
\centering
\footnotesize
\begin{tabular}{@{}lcc@{}}
\toprule
& \code{AggregatedCapacity} & result \\
\midrule
with footprint  & \{d1: 2\} & refused (safe) \\
empty footprint & \{\}      & admitted (over-commit) \\
\bottomrule
\end{tabular}
\caption{[Measured probe] Capacity probe. Both arms hold \code{AllocatedSharedDevice\allowbreak IDs}
fixed and vary only \code{AggregatedCapacity}; the allocator's decision follows the
footprint, not the share identity. The empty-footprint arm is
off-manifold (the scheduler never emits a share without its footprint), so
it localizes the deciding field rather than modeling a realizable
configuration.}
\label{tab:contrast}
\end{table}

The probe localizes the deciding field but does not by itself establish
causation, since its empty-footprint arm is off-manifold. The causal evidence
for the footprint is the constructive counter experiment of
\S\ref{sec:eval}: supplying counters an allocation-time footprint prevents the two encoded counter-mutation mechanisms on the tested inputs. Capacity shows that one workable
encoding already ships. Whether it is the right one for counters,
compatibility, and version skew is the design question we take up next.

\section{Design Implications}
\label{sec:design-space}

Fixing the class is not a single edit. It requires deciding which inventory
fields may change under a live allocation, and how the allocator should learn
a committed effect it can no longer read from the slice.

\paragraph{Field lifecycle.} Treating every \code{ResourceSlice} field as
immutable would break dynamic device management; letting any field rewrite a
committed allocation is what causes the bug. Table~\ref{tab:lifecycle} sketches
a review taxonomy. \code{ConsumedCapacity} is already allocation-authoritative.
The open question is where \code{ConsumesCounters}, compatibility groups, and
\code{allowMultipleAllocations} belong, and each answer needs community
agreement.

\begin{table}[tbp]
\centering
\footnotesize
\begin{tabularx}{\columnwidth}{@{}p{0.30\columnwidth}X@{}}
\toprule
Class & Intended rule \\
\midrule
Selection-only & Affects future candidates; must not reinterpret a committed effect. \\
Allocation-authoritative & Materialized at allocation; committed-state consumers read the allocation record. \\
Stable while referenced & May stay in inventory, but changing it under a live reference is invalid or must be detectable. \\
Bounded mutable & May change within a conservation bound; an unsafe decrease blocks new use. \\
Dynamic operational & Expected to change (health, readiness) without touching ownership or accounting. \\
\bottomrule
\end{tabularx}
\caption{[Source-inspected taxonomy; not measured] A lifecycle taxonomy for
allocation-relevant fields. It is a review tool derived from reading the API and
allocator source, not a finished classification or a measured result.}
\label{tab:lifecycle}
\end{table}

\paragraph{Continuity mechanisms.} Given a field whose committed effect must
persist, several encodings could carry it (Table~\ref{tab:designspace}). A
driver contract forbids changing allocation-sensitive fields under a live
reference. That is cheap, but it cannot catch a buggy or version-skewed
publisher by itself. A full allocation-time snapshot replays everything, at the
cost of large status objects and the risk of reusing stale pool-internal
semantics for a future allocation. A typed committed footprint stores only the
normalized effect needed for accounting and release, which is what capacity
does today; it needs each feature to define a bounded effect, and it does not
prove a same-name device is the same physical incarnation. A semantic revision
or digest detects drift and supports conservative quarantine, but reconstructs
no charge on its own. A hybrid is plausible and adds version-skew surface. We
do not claim a winner. Our result is narrower: the typed-footprint point
already exists in the codebase and works for capacity.

\begin{table}[tbp]
\centering
\small
\begin{tabularx}{\textwidth}{@{}p{0.18\textwidth}p{0.19\textwidth}p{0.18\textwidth}X@{}}
\toprule
Mechanism & Historical charge & Drift handling & Main unresolved risk \\
\midrule
Driver contract & not recorded & depends on driver & silent contract violation \\
Full snapshot & replayable & directly comparable & stale semantics and schema growth \\
Typed footprint & replayable effect & partial & identity and transitive references \\
Revision/digest & not replayable & fail closed on mismatch & canonicalization or missed revision bump \\
Hybrid & replayable + identity & fail closed on identity mismatch & version-skew and storage surface \\
\bottomrule
\end{tabularx}
\caption{Qualitative design space, not measured results. The table is a review
framework; it does not claim that these mechanisms are exhaustive or that one
has already been selected by Kubernetes maintainers.}
\label{tab:designspace}
\end{table}

\section{Threats to Validity}
\label{sec:threats}

\paragraph{Internal validity.} The generator was written with the known bugs
in mind, so a high failure yield partly reflects that design. We report unique
mechanism classes, not raw seed counts, to blunt this. The three allocator
variants share a base, so their agreement is a consistency check, not
independent replication. Our first fix arm is an input-rewriting proxy, which
could confound the result; to remove that confound we also patched the allocator
code path (\S\ref{sec:design}) and ran the fix paired, so the counter result no
longer rests on input rewriting. The compatibility class is reproduced and fixed
in the code path (including a fail-open regression --- a committed no-group
device's allEmpty constraint being dropped --- caught in adversarial review and
corrected), but on a single reproducer, not a campaign. The reference model is
separate accounting code, but
it records each footprint only after the real allocator picks a device, so
device selection still comes from the system under test. A fully independent
oracle remains future work.

\paragraph{Construct validity.} The properties concern scheduler admissions.
Device runtime behavior, physical failure, and kubelet preparation are separate
questions. The oracle assumes a fixed counter total, so genuine physical
capacity loss is out of scope and would need a distinct degraded-mode policy. A
synthetic counterexample matters only when its concrete trace is reachable
through real APIs. Ours replay through the real allocator, though not yet
through a live cluster.

\paragraph{External validity.} Public issues and an adversarial campaign show
that a class is reachable, not how often it occurs across real clusters and
drivers. A prevalence claim would need driver telemetry or workload-derived
update traces.

\paragraph{API evolution.} Legacy claims, mixed scheduler versions, downgrade,
and feature-gate changes can invalidate an otherwise safe encoding. Any fix must
define read and write behavior for each skew direction, and disabling a writer must
not make committed state disappear. The Kubernetes DropDisabledFields plus
grandfathering convention already preserves a field written under a feature across a
downgrade. Our prototype gates the durable read per committed device (not a global
\code{len(map)>0} switch) and tags each committed device's footprint with a
provenance: \emph{Authoritative} (a complete footprint; subtract it), \emph{Legacy}
(a pre-feature claim that never carried a footprint; fall back to the slice, the
pre-feature default), \emph{Missing} (a feature-era footprint expected but absent),
or \emph{Corrupt} (present but malformed). Missing and Corrupt fail closed; this is
the deliberate, safety-critical departure from the convention's ``absent field
$\rightarrow$ pre-feature default,'' because for a committed charge that default is
an under-count, i.e.\ an over-commit. A companion tag for compatibility distinguishes
an explicit empty group list (\emph{PresentEmpty}, an active allEmpty constraint)
from an absent entry, so the reader never conflates ``consumed with no group'' with
``not recorded.'' A two-regime $\times$ five-group matrix test (\S\ref{sec:eval})
exercises every provenance class: on a full pool every class refuses (safety), and on
a pool with spare capacity Authoritative/Legacy/mixed admit (precise accounting)
while Missing/Corrupt refuse (fail closed), so the model is neither an
all-or-nothing switch (which under-counts the mixed case) nor a blanket poison (which
would over-refuse the spare case). What is \emph{not} built is a real API
completeness marker carried on the claim itself (the prototype supplies the
provenance in \code{AllocatedState} directly) and a live-cluster test of each skew
direction; and a Legacy claim on a \emph{mutated} slice still under-counts (the
pre-feature behavior the feature fixes only for claims allocated under it).

\paragraph{Quarantine granularity and its availability cost.} Failing closed on
information loss has a price whose size is a function of the quarantine's granularity.
Our prototype poisons the whole pool (\code{poisonedCounterPools} is keyed by pool),
the coarsest and safest choice. We measure the collateral: with $N$ committed devices
sharing a counter set and one device's footprint Missing, the whole pool refuses new
allocations, so all of the pool's free capacity is quarantined by a single lost
footprint, and the loss scales linearly with pool size (measured for
$N \in \{2,4,8,16\}$: $2,4,8,16$~Gi of free capacity taken offline, respectively,
while only one device ($\sim$1~Gi) actually lost information). A finer quarantine
would recover most of it: keying the poison by (pool, counter set) spares the pool's
other counter sets, and per-device keying spares all but the affected device. We report
the whole-pool cost as measured and the finer granularities as projections with the
stated reasoning, since only whole-pool is implemented; the finer keying is a
straightforward but unbuilt refinement.

\paragraph{Evidence tiers.} We separate what we \emph{measured} (the allocator read-cost
ratio with a confidence interval, and scheduler-level throughput as run-to-run
distributions), \emph{classified} (which
operation triggers a violation; e.g.\ the 822/177 presence-only reach is
modeled, not the result of executing the presence-only patch),
\emph{replayed} (paired-state repair on 876/999 concrete traces),
\emph{source-inspected} (the merged compatibility API and allocator; the
capacity accounting path), and \emph{hypothesized} (production prevalence; the
cost of a real status-backed implementation). Only the first tier is a
measurement; the paper's claims are scoped to their tier.

\paragraph{Correlation is not causation.} We are explicit about attributions the
data does \emph{not} license. A 99.9\% adversarial-campaign failure rate is a
yield under a generator that deliberately drops and shrinks committed devices; it
is not deployment prevalence. Baseline-999/fix-0 is not ``the same 999 states were
repaired'': paired-state, 876 are on an identical trajectory and 123 diverge
earlier. That a durable field co-varies with a safe admission does not prove the
field is the \emph{only} safe design; and three allocator variants agreeing is one
shared code path re-run, not three independent replications; and one passing
compatibility trace does not solve the compatibility class.

\paragraph{Comparing mechanisms.} The over-commit can be addressed by more than one
mechanism, and no single one dominates; we compare three on identical mutated-slice
scenarios. \textbf{M1}, the \emph{typed committed footprint} we implement, records each
committed device's allocation-time footprint and subtracts it, so it is safe and keeps
availability under value mutation; because it keys the footprint by device name it has
no identity check, so a name reused for a different backing device gets a stale footprint
(identity-unsafe). \textbf{M2}, \emph{semantic revision with quarantine}, stores only a
revision marker and fails closed when a committed device's revision changes; it is the
cheapest ($O(1)$ per device) and safe by construction---it quarantines on any change---but it cannot recover the committed value,
so it quarantines every value mutation and loses availability that M1 keeps. \textbf{M3},
a \emph{typed footprint plus incarnation} hybrid, recovers the value like M1 and also
detects a reused name (incarnation change) so it never applies a stale footprint; it is
safe, available, and identity-safe at the highest storage cost. In the modeled scenarios M2 and M3 fail closed on identity change, while M1 can apply a stale footprint after name reuse. M2 may also reject safe value mutations that M1 can continue to account. Only M1 is implemented in the allocator fork, and even that implementation has incomplete reference-closure and rollout semantics; M2 and M3 are decision-rule models (M2 grounded
in \code{ResourcePool.Generation}; M3's incarnation marker is a proposed field, not
shipped), so this is a design-space comparison, not an endorsement of one point.

\paragraph{Other alternatives and caveats.} A driver \emph{lifetime-immutability
contract} (accounting topology stable while a \code{DeviceID} is referenced) is a further
design we do not evaluate. We also cannot yet exclude a generator bias, or an
oracle/adapter defect (no full mutation testing), as partial explanations of the yield.
A durable footprint prevents \emph{new} over-allocation but cannot restore genuinely lost
physical capacity (a distinct degraded-mode question), and the whole-pool fail-closed
policy, though safe, rejects legitimate requests --- an availability cost we characterize
but do not minimize.

\section{What Remains}
\label{sec:remains}

The current evidence supports a focused counter-correctness result and a
candidate lifetime contract, not a complete cross-feature DRA solution. Four
steps separate this version from a production system and from an OSDI-level
claim.

First, the historical representation must be per allocation and
per component, with explicit states for authoritative empty values, legacy
absence, missing data, corruption, and device incarnation. Unknown counter-set
or counter-name references must quarantine the smallest safe scope rather than
be interpreted as zero. Second, a built-in versioned
\code{ResourceClaim.status} field must be implemented and exercised across
real scheduler restarts, mixed scheduler versions, feature-gate transitions,
and downgrade. Third, the checker must become more independent through
mutation testing and a separately implemented safe-selection model. Fourth,
safety and availability must be compared request-by-request across the current
allocator, whole-pool fail-close, finer quarantine, typed footprints, semantic
revisions, and a hybrid design. Production evaluation must then measure status
size, API-server and etcd writes, watch traffic, scheduler memory, tail
latency, and restart reconstruction.

A frozen held-out corpus and at least one generator-unencoded,
upstream-confirmed bug would strengthen the claim that the method generalizes
beyond the failure mechanisms used to design it. Driver-derived update traces
would additionally inform likelihood; the adversarial yields in this paper do
not.

\section{Related Work}

\paragraph{Stateful testing of state machines.} \toolname{}
builds on stateful property-based testing~\cite{quickcheck,quviq},
delta-debugging~\cite{zeller}, Jepsen-style history checking~\cite{jepsen}, and
differential testing~\cite{mckeeman98}. Its methodological adaptation is to
report both decision-preserving replay, which holds the selected allocation
trajectory fixed through a comparison point, and intent-preserving replay,
which exposes earlier policy divergence. We do not claim paired replay itself
as a generally new testing paradigm; the DRA-specific contribution is the
combination of these protocols with committed-effect continuity and
resource-accounting oracles.

\paragraph{Kubernetes control-plane testing.} Sieve perturbs a \emph{controller}'s view of
cluster state to surface reconciliation bugs~\cite{sieve}; \toolname{} instead perturbs
the \emph{allocator}'s view of inventory (republished \code{ResourceSlice}s) and checks a
committed-effect-continuity invariant with the paired oracle above, so both the subsystem
and the oracle differ. Acto explores the custom-resource state space to test operator
convergence~\cite{acto}; Kivi model-checks controller and event interactions~\cite{kivi}
and Anvil proves reconciliation liveness~\cite{anvil}---verification and operator-level
testing, not an allocator's accounting. MeshTest pairs a semantic oracle with
configuration generation for service meshes~\cite{meshtest}, a different domain. We are not
aware of prior work on the DRA allocator's semantics.

\paragraph{Silent semantic violations.} Oathkeeper learns semantic rules from past
failures and checks them at runtime~\cite{oathkeeper}; T2C derives runtime checkers from
existing system tests~\cite{t2c}. Detecting silent inconsistency is not itself new; what is
specific here is a committed-effect-continuity property for DRA over a state space that
combines inventory revision, allocation history, and feature composition, together with the
paired-replay oracle that localizes its violations. The Kubernetes network-driver
model~\cite{knd} benchmarks DRA for networking but does not study allocator correctness.

\paragraph{Inventory and commitment in other resource managers.}
OpenStack Placement explicitly separates resource-provider inventories from
consumer allocations and associates generations with both provider and
consumer updates~\cite{openstackplacement}. It does not directly model every
DRA feature, but it is an important contrasting design: committed usage is a
first-class allocation record rather than a value reconstructed from mutable
provider inventory. Generations, epochs, device incarnations, and fencing
tokens are related mechanisms for stale-state detection, but they are not
interchangeable: an incarnation can detect same-name replacement, whereas a
fencing protocol additionally requires the protected resource to reject stale
actors.

\section{Conclusion}

Mutable inventory can change what DRA may allocate next; it must not silently
change the accounting effect of an allocation already committed in
\code{ResourceClaim.status}. On pinned allocator revisions, targeted campaigns,
one-minimal traces, and bounded exploration expose a counter-resurrection
failure class. Decision-preserving replay provides like-for-like repair
evidence for 876 of 999 recorded baseline failures; 123 traces diverge earlier
and remain inconclusive. An allocator-path footprint prototype prevents the
tested counter violations, while compatibility reference closure, independent
oracle validation, versioned status semantics, rollout safety, and production
cost remain open.

The durable principle is narrower than any one API proposal: when a committed
effect cannot be reconstructed reliably, the allocator may sacrifice
availability, but it must not treat that effect as zero. Establishing that
contract precisely is the main result of this arXiv v1; implementing and
evaluating it as a complete Kubernetes feature is subsequent work.

\section*{Artifact Availability}
The source archive submitted for this arXiv v1 contains the manuscript sources
only. It does not include the executable tester, raw experiment outputs, or an
immutable public artifact release. Quantitative results in this version are
therefore author-reported and should not be interpreted as independently
reproduced. A public artifact should precede any stronger reproducibility
claim.

\section*{Generative-AI Use Disclosure}
OpenAI ChatGPT was used to assist with literature-search planning, adversarial
review, manuscript restructuring and drafting, language editing, and document
and layout checks. The author reviewed and revised the AI-assisted material,
verified the cited sources and reported claims against the available research
record, and assumes full responsibility for the final manuscript. No AI system
is listed as an author.

{\small \bibliographystyle{plain}
\bibliography{refs}}

\end{document}